\documentclass[twocolumn,twocolappendix,tighten]{aastex7}
\usepackage{graphicx}
\usepackage{amsmath}
\usepackage{scalerel}
\usepackage{apjfonts}
\usepackage{tikz}
\usetikzlibrary{svg.path}
\usepackage{comment}
\usepackage{array,multirow,color,tablefootnote}
\usepackage{xcolor}

\definecolor{orcidlogocol}{HTML}{A6CE39}
\tikzset{
  orcidlogo/.pic={
    \fill[orcidlogocol] svg{M256,128c0,70.7-57.3,128-128,128C57.3,256,0,198.7,0,128C0,57.3,57.3,0,128,0C198.7,0,256,57.3,256,128z};
    \fill[white] svg{M86.3,186.2H70.9V79.1h15.4v48.4V186.2z}
                 svg{M108.9,79.1h41.6c39.6,0,57,28.3,57,53.6c0,27.5-21.5,53.6-56.8,53.6h-41.8V79.1z M124.3,172.4h24.5c34.9,0,42.9-26.5,42.9-39.7c0-21.5-13.7-39.7-43.7-39.7h-23.7V172.4z}
                 svg{M88.7,56.8c0,5.5-4.5,10.1-10.1,10.1c-5.6,0-10.1-4.6-10.1-10.1c0-5.6,4.5-10.1,10.1-10.1C84.2,46.7,88.7,51.3,88.7,56.8z};
  }
}

\newcommand\orcidicon[1]{\href{https://orcid.org/#1}{\mbox{\scalerel*{
\begin{tikzpicture}[yscale=-1,transform shape]
\pic{orcidlogo};
\end{tikzpicture}
}{|}}}}

\begin{document}

\title{Evidence of Aqueous Alteration on the Collisionally Processed Surface of a Jupiter Trojan}

\correspondingauthor{Ian Wong}

\author[0000-0001-9665-8429]{Ian~Wong}
\affiliation{Space Telescope Science Institute, 3700 San Martin Drive, Baltimore, MD 21218, USA}
\email[show]{iwong@stsci.edu}

\author[0000-0003-4778-6170]{Matthew~Belyakov}
\affiliation{Division of Geological and Planetary Sciences, California Institute of Technology, Pasadena, CA, USA}
\email{mattbel@caltech.edu}

\author[0000-0001-9265-9475]{Joshua~P.~Emery}
\affiliation{Department of Astronomy and Planetary Science, Northern Arizona University, Flagstaff, AZ, USA}
\email{joshua.emery@nau.edu}

\author[0000-0002-8255-0545]{Michael~E.~Brown}
\affiliation{Division of Geological and Planetary Sciences, California Institute of Technology, Pasadena, CA, USA}
\email{mbrown@caltech.edu}

\author[0000-0002-6013-9384]{Keith~S.~Noll}
\affiliation{Planetary Science Institute, Tucson, AZ, USA}
\email{knoll@psi.edu}

\begin{abstract}
While substantial progress has been made in understanding the surface composition of Jupiter Trojans, their bulk properties remain poorly understood. Collisional families offer a powerful window into the internal chemical composition of primitive asteroids, as well as the thermophysical processes that have shaped their interiors since the time of formation. Recent JWST observations of the collisional fragment Eurybates uncovered a unique CO$_2$ feature not seen on other Trojans, suggesting that the CO$_2$ may stem from impact excavation of carbon-bearing material from the interior. This Letter presents JWST/NIRSpec observations of Ennomos, the largest member of its namesake collisional family. The 1.7--4.9\,$\mu$m spectra of Ennomos display strong CO$_2$ absorption bands analogous to the feature seen on Eurybates. In addition, Ennomos exhibits prominent carbonate signatures, indicating a water-rich interior and significant past aqueous alteration from radiogenic, accretional, and/or impact-induced heating. Based on comparisons with laboratory carbonate samples, the measured carbonate features are consistent with pure calcite, magnesium-bearing calcite containing 15\%--25\% magnesium, and siderite with a roughly 2:1 iron-to-magnesium ratio. The CO$_2$ on both Eurybates and Ennomos is plausibly derived from radiolysis of carbonates exposed to the surface during the family-forming impacts.

\end{abstract}

\keywords{\uat{Jupiter Trojans}{894}; \uat{Infrared spectroscopy}{2285}; \uat{Surface composition}{2115}; \uat{James Webb Space Telescope}{2291}}


\section{Introduction}\label{sec:intro}

Current models of the early solar system posit that the Jupiter Trojans formed in the same primordial transneptunian planetesimal disk as the present-day Kuiper belt before being scattered inward onto Jupiter-resonant orbits during a chaotic episode of giant planet migration \citep[e.g.,][]{Morbidelli2005Natur,Nesvorny2013ApJ}. However, the measured spectra of these two populations bear little resemblance to one another: while Kuiper belt objects display a wide range of volatile ices \citep[e.g.,][]{Brown2023PSJ,Pinilla-Alonso2025NatAs}, the surfaces of similarly sized Trojans are largely devolatilized, with weak absorption features consistent with refractory OH- and/or NH-bearing species and aliphatic organics \citep{Emery2011AJ,Brown2016AJ,Wong2024PSJ,Brown2025PSJ}. Moreover, the extent to which the observable surface properties of Trojans reflect the overall bulk composition has not been adequately explored.

Collisional families provide a novel perspective on the formation and evolutionary history of Trojans. The interior material excavated by impacts may retain molecular signatures that are obscured or attenuated on the more weathered surfaces of nonfamily objects. Photometric surveys of the Eurybates and Ennomos families have demonstrated that their members are systematically bluer than the background (i.e., not part of a collisional family) population \citep{Fornasier2007Icar,DeLuise2010Icar,Wong2023AJ}, indicating distinct surface compositions. A recent JWST spectrum of Eurybates---the largest member of its namesake family---revealed a peculiar feature of trapped or mineral-bound CO$_2$ that is absent on nonfamily Trojans, suggesting that its presence on Eurybates's surface might be related to the family-forming impact \citep{Wong2024PSJ}. Observations of additional collisional fragments promise to expand the characterization of impact-excavated material across the Trojan population and constrain the bulk properties of these enigmatic bodies.

\begin{figure*}[t]%
\centering
\includegraphics[width=0.9\textwidth]{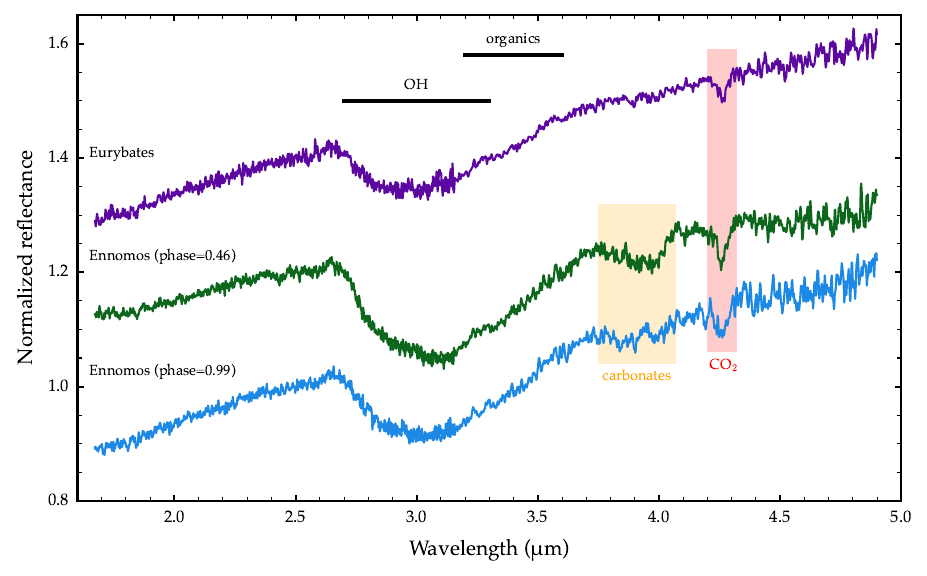}
\caption{The reflectance spectra of Ennomos at the two opposite rotational phases are shown in blue and green, alongside the spectrum of Eurybates (purple) obtained as part of JWST program \#2574 \citep{Wong2024PSJ}. The major absorption features are labeled by their respective molecular attributions. The spectra are normalized to unity at 2.5\,$\mu$m and offset for clarity. Both Ennomos and Eurybates show prominent solid CO$_2$ absorption bands at 4.25\,$\mu$m. Only Ennomos displays robust carbonate signatures at 3.8--4.0\,$\mu$m, with the amplitude of the feature being significantly stronger on the $\phi\,=\,0.46$ hemisphere.}\label{fig:jwst}
\end{figure*}

\begin{figure*}[t]%
\centering
\includegraphics[width=\textwidth]{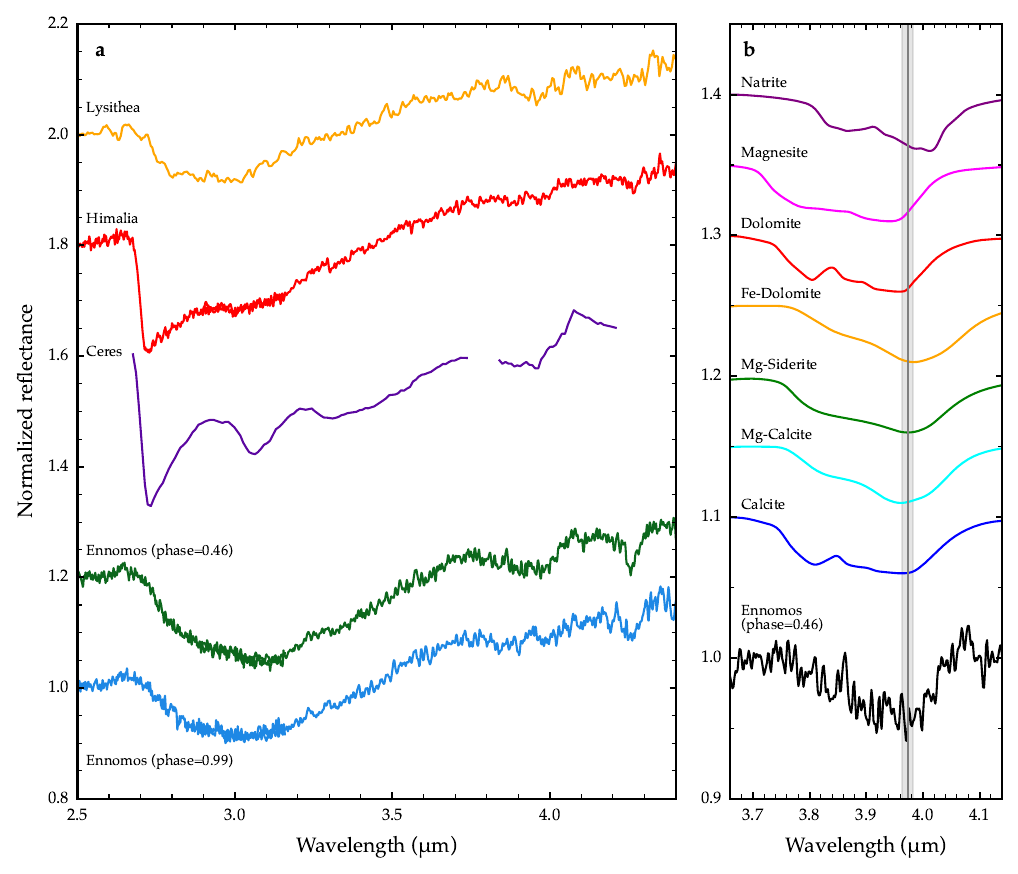}
\caption{(a) The reflectance spectra of Ennomos are plotted alongside the globally averaged spectrum of Ceres derived from Dawn data \citep{Marchi2018,Kurokawa2020} and JWST/NIRSpec spectra of the Jovian irregular satellites Himalia and Lysithea \citep{Sharkey2025PSJ}. The spectra show 3.8--4.0\,$\mu$m carbonate signatures of varying band strengths. While Himalia and Ceres display prominent Mg-rich hydrated phyllosilicate bands centered at $\sim$2.7\,$\mu$m, those features are absent on Ennomos and Lysithea, indicating less intensive aqueous alteration. (b) Comparison between the continuum-removed carbonate feature in the $\phi\,=\,0.46$ Ennomos spectrum and a representative sample of laboratory carbonate spectra \citep{Bishop2021E&SS}. The measured band center and $1\sigma$ uncertainty region of Ennomos's carbonate signature is denoted by the vertical black line and shaded region. The observed carbonate feature on Ennomos is broadly consistent with calcite, Mg-calcite, and Mg-siderite.}\label{fig:comparison}
\end{figure*}

Near-infrared spectroscopic observations of Ennomos, the largest fragment within its eponymous family, were obtained with the JWST Near Infrared Spectrograph (NIRSpec) in 2026 February. Notably, this object is the only Trojan for which large-scale surface inhomogeneity has been robustly measured: previous ground-based spectroscopic measurements at wavelengths below 2.5\,$\mu$m revealed significant rotational variability, with the optical continuum oscillating between colors comparable to the background Trojans and much bluer spectral slope values akin to the Eurybates family \citep{Emery2023EGU,Emery2024SSRv}. This finding suggests that the family-forming impact may have been subcatastrophic, with some regions being collisionally resurfaced or altered and others retaining much of the primordial regolith. Ennomos's measured rotational pole has an ecliptic latitude of $\beta=75^{\circ}$ \citep{Hanus2023}, and therefore its viewing geometry is nearly equatorial at all apparitions. As such, the attested rotational variability reflects significant longitudinal variations in surface properties. Two separate JWST visits were scheduled, targeting the endmember longitudes in the spectral slope variation. Following the zero-point convention adopted in this Letter (see Appendix~\hyperref[sec:obs]{A}), the JWST observations occurred at rotational phases of $\phi\,=\,0.99$ and $\phi\,=\,0.46$, with the latter sampling Ennomos's bluest surface regions.

\section{JWST/NIRSpec Spectra of Ennomos}

The measured reflectance spectra from the two observations, spanning 1.7--4.9\,$\mu$m at a spectral resolution of $\sim$1000, are plotted in Figure~\ref{fig:jwst}; the data reduction, spectral extraction, and thermal tail removal methodologies are described in Appendices~\hyperref[sec:red]{B}--\hyperref[sec:tail]{C}. As with other Trojans observed to date, the broad absorption complex spanning 2.7--3.6\,$\mu$m dominates this region of the spectrum \citep{Brown2016AJ,Wong2024PSJ,Brown2025PSJ}. As discussed in \citet{Wong2024PSJ}, this feature is a composite spectral signature consisting of (1) a band due to OH-bearing minerals with a minimum near 3.0--3.1\,$\mu$m that may include additional contributions from NH-bearing species, and (2) a separate, overlapping absorption spanning 3.2--3.6\,$\mu$m that is characteristic of macromolecular aliphatic organic molecules (e.g.,\,tholins). These features on Ennomos are the strongest among the Trojan spectroscopic sample. From the figure, it is also evident that Ennomos's spectral variations with rotational phase continue through to the longer wavelengths probed by JWST: all detected absorption bands between 2.5 and 4.5\,$\mu$m are systematically deeper in the $\phi\,=\,0.46$ spectrum than at $\phi\,=\,0.99$.

The CO$_2$ band near 4.25\,$\mu$m, first seen on Eurybates, is also present on Ennomos, suggesting that this feature is a consequence of impact-related processes on both objects. A Gaussian fit to the continuum-removed band profile (see Appendix~\hyperref[sec:abs]{D}) yielded statistically identical band centers of $4.261\,\pm\,0.002$\,$\mu$m for Eurybates, $4.258\,\pm\,0.003$\,$\mu$m for Ennomos at $\phi\,=\,0.99$, and $4.259\,\pm\,0.002$ $\mu$m for Ennomos at $\phi\,=\,0.46$, suggesting that the manner in which CO$_2$ is trapped within the regolith is comparable across both objects. Given that pure CO$_2$ ice rapidly sublimates at typical Trojan surface temperatures ($\sim$120\,K), this band has been attributed instead to some form of complexed or bound CO$_2$ within a refractory surface constituent \citep{Wong2024PSJ}. This characterization is quantitatively supported by the measured band centers, which lie at shorter wavelengths than in crystalline CO$_2$ ice (4.268\,$\mu$m).

The spectra of Ennomos display an additional feature at 3.8--4.0\,$\mu$m, which is consistent with carbonate-bearing minerals---the first such detection on a Trojan. The carbonate functional group (CO$_3$) possesses numerous overtone and combination bands throughout the near-infrared \citep[e.g.,][]{Adler1963AmMin,Scheetz1977AmMin,Lane1997JGR}, with the strongest features, located at 3.8--4.0 $\mu$m, corresponding to the combined $\nu_1$+$\nu_3$ symmetric and asymmetric stretching modes, as well as its band-splitting counterpart $\nu_1$+$\nu_3'$. At $\phi\,=\,0.46$, the two bands merge into a single broad triangular band profile, while at $\phi\,=\,0.99$ the features are more distinct and markedly shallower. The presence of carbonates on Ennomos is a direct indicator of past aqueous alteration, offering a valuable window into the role of thermochemical processes in shaping the properties of Trojans.

Analogous bands have been observed on Ceres, where carbonates are ubiquitous across the surface \citep{Rivkin2006,deSanctis2016,Carrozzo2018}; the globally averaged calibrated reflectance spectrum from the Dawn mission \citep{Marchi2018,Kurokawa2020}, plotted in Figure~\ref{fig:comparison}(a), shows a deep 3.8--4.0\,$\mu$m carbonate band morphologically similar to the feature in the $\phi\,=\,0.46$ Ennomos spectrum. Carbonate features have also been detected in the JWST spectra of several irregular satellites of Jupiter \citep{Sharkey2025PSJ}: on Himalia, the 3.8--4.0\,$\mu$m carbonate signatures closely mirror the narrow, distinct bands seen on Ennomos at $\phi\,=\,0.99$, while on Lysithea, only the $\nu_1$+$\nu_3$ component centered at $\sim$3.95\,$\mu$m is apparent (Figure~\ref{fig:comparison}(a)). Both of these objects are members of the Himalia collisional family, and the presence of carbonates on their impact-altered surfaces suggests a similar formation scenario for Ennomos's carbonates. 

A careful examination of the spectrum of Eurybates, which was reprocessed as part of this analysis, hints at weak features in the 3.8--4.0\,$\mu$m region. While quantitative band analysis did not retrieve statistically significant ($>3\sigma$) band depths, the shared history of past collisional alteration between Eurybates and Ennomos, as well as the strong CO$_2$ absorption band at 4.25\,$\mu$m apparent on both objects, suggests that carbonates may be present in low abundances on Eurybates's surface. This possibility is supported by a recent analysis of Eurybates's emissivity spectrum, derived from observations obtained with the JWST Mid-Infrared Instrument, which revealed a 6.8\,$\mu$m feature that is commonly attributed to carbonate-bearing minerals \citep{martin2026}.

The measured spectra of many carbonate-bearing objects throughout the middle solar system strongly diverge from the spectra of Ennomos at shorter wavelengths. On carbonate-bearing main-belt asteroids, including Ceres, Hygiea \citep{rivkin2025}, and the collisional family members Klio \citep{lepivertjolivet2025}, Polana \citep{arredondo2025}, and Eulalia \citep{mcclure2025}, as well as the Jovian irregular satellite Himalia, the carbonate detections are accompanied by a sharp 2.7\,$\mu$m absorption band---the characteristic signature of hydrated magnesium-rich phyllosilicates---which is absent on Ennomos. This discrepancy indicates that the surface of Ennomos has a distinct mineralogy and aqueous alteration history from most other carbonate-bearing objects and is instead more comparable to the Jovian irregular satellite Lysithea, which has a broad, rounded 3\,$\mu$m absorption band similar to Ennomos.

A more detailed picture of Ennomos's carbonates can be gleaned from comparisons with laboratory spectra. The positions of the band centers are highly sensitive to the mineral structure, types of bound cations, and their respective stoichiometric ratios, providing a powerful metric for constraining the chemical composition of the carbonate-bearing constituent. In general, increasing the iron (Fe) or alkali fraction relative to pure calcite (CaCO$_3$) induces a shift in the band centers to longer wavelengths, while the opposite effect is observed when increasing magnieusm (Mg) abundance \citep{Bishop2021E&SS}. In Figure~\ref{fig:comparison}(b), the JWST spectra of Ennomos are plotted alongside a representative sample of laboratory carbonate spectra (Appendix~\hyperref[sec:lab]{E}). Focusing on the deep $\nu_1$+$\nu_3$ band in the $\phi\,=\,0.46$ Ennomos spectrum, which has an absorption maximum at $3.984\,\pm\,0.008$\,$\mu$m, the position and shape of the feature are matched by pure calcite, Mg-calcite samples containing 75\%--85\% Ca and 15\%--25\% Mg, and Mg-siderite with a roughly 2:1 ratio of Fe to Mg. Alkali-rich carbonates such as natrite (Na$_2$CO$_3$), with band centers longward of 4.0\,$\mu$m, are strongly excluded as the predominant carrier of the 3.8--4.0\,$\mu$m feature. Carbonates with high Fe abundances are likewise disfavored due to their relatively long-wavelength band minima. Conversely, Mg-rich carbonates such as dolomite and magnesite have shorter-wavelength band minima that are also inconsistent with the feature on Ennomos.

In the case of the $\phi\,=\,0.99$ Ennomos spectrum, while the band centers are statistically identical to the corresponding values on the opposite hemisphere---implying a similar carbonate mineralogy---the overall 3.8--4.0\,$\mu$m spectral shape is not matched by any laboratory carbonate spectrum. In particular, the sharp separation between the roughly equal-depth $\nu_1$+$\nu_3$ and $\nu_1$+$\nu_3'$ bands is a unique characteristic. Systematic explorations of grain-size effects on carbonate spectra have demonstrated that the individual bands become narrower and more distinct with decreasing grain size \citep{deAngelis2019,Bishop2021E&SS}. Although the extant spectral library does not include samples that are sieved to sub-10\,$\mu$m grain sizes, the prevailing trend suggests that micron-sized carbonate minerals may exhibit analogous band profiles to the spectral features in the $\phi\,=\,0.99$ Ennomos spectrum. 


\section{Discussion}
The detection of carbonates on Ennomos has far-reaching implications for the current understanding of the bulk composition, formation environment, internal processing, and collisional evolution of Trojans. Given that carbonates are a product of aqueous alteration of carbon-bearing species \citep[e.g.,][]{Brearley2006}, their presence on Ennomos serves as the first definitive spectroscopic evidence of abundant water within the interior of Trojans. While orbital characterization of Trojan binary systems \citep{Marchis2014,Berthier2020,Brown2021} and ensemble analyses of the rotational period distribution \citep{Mottola2011,French2015} have yielded bulk density measurements of $\lesssim$1\,g\,cm$^{-3}$---consistent with high porosity and an ice-rich composition---the spectral signature of water ice has not been detected, constraining the relative water ice abundance across Trojan surfaces to at most a few percent \citep{Yang2007AJ}. The carbonates in the collisionally resurfaced regolith of Ennomos firmly establish that water is present in sufficient amounts throughout the body to have enabled pervasive aqueous alteration.

Crucially, the results of the JWST observations provide an explanatory framework that directly links carbonates and CO$_2$ within the wider picture of carbon chemistry across the Trojan population. On primitive ice-rich planetesimals, CO$_2$ can serve as both the precursor to and the irradiation product of carbonate-bearing minerals. If the Trojans formed in the outer solar system, as recent models posit, they would have accreted a rich assortment of volatile ices, including CO$_2$, which is omnipresent across the spectroscopic sample of Kuiper belt objects \citep{Brown2023PSJ,Pinilla-Alonso2025NatAs}. When the Trojans were transported into their present-day orbits at $\sim$5\,au, any CO$_2$ ice in the outermost layers would have been lost through sublimation---consistent with the absence of carbonate or CO$_2$ signatures on the surfaces of nonfamily Trojans. However, the repository of CO$_2$ within the interior would have persisted, enabling subsequent thermochemical production of carbonates upon dissolution into meltwater. It is important to note that aqueous alteration of other carbon-bearing refractories, such as the organic-rich material found in carbonaceous chondrite meteorites, can also yield carbonate-bearing minerals \citep[e.g.,][]{Alexander2015,Froh2023}. The viability of this alternative avenue of carbonate formation is supported by the observed aliphatic organic features across the extant Trojan spectra \citep{Brown2016AJ,Wong2024PSJ,Brown2025PSJ}.

Upon exposure to the surface following an impact, carbonate-bearing minerals are subjected to irradiation by solar wind particles. A recent laboratory study of CaCO$_3$ electron bombardment that simulated the space weathering environment on Europa's surface demonstrated the radiolytic production of CO$_2$, which is stabilized against sublimation within the surrounding mineral matrix \citep{Pandya2026PSJ}. Notably, the resultant CO$_2$ band is situated at wavelengths that are consistent with the measured band centers on Ennomos, thereby providing a natural explanation for the observed CO$_2$ feature given the attested presence of carbonates. The analogous band profile of the CO$_2$ feature on Eurybates suggests the same carbonate-derived radiolytic origin and supports the aforementioned claim of a minor carbonate contribution to its surface composition. More broadly, carbonates may serve as a critical intermediary between the initially accreted carbon-bearing species and the CO$_2$ observed on the surfaces of small bodies across the middle solar system, including Jovian and Saturnian irregular satellites and C-complex asteroids.

The provenance of carbonates on asteroidal bodies has been extensively explored, primarily in relation to Ceres and carbonaceous chondrites, and much of the following discussion builds off of these insights. There are two possible scenarios for carbonate formation in primitive asteroids, both of which may be relevant to Ennomos: (1) internal production from water--rock interactions facilitated by radiogenic heating and/or residual heat of formation, and (2) later formation from impact-induced water-ice melt.

In the first scenario, the intensity of aqueous alteration stemming from internal heating depends critically on object size, ice-to-rock ratio, and the timing of formation: large objects that accreted early with significant amounts of short-lived radionuclides (e.g., $^{26}$Al) are most amenable to extensive interior thermal processing \citep[e.g.,][]{McSween1979,Grimm1989,Krot2006}. The range of heating extent manifests as a progressive sequence of increasingly altered mineralogies. Initial formation of calcite at low temperatures gives way to precipitation of Fe- and then Mg-rich carbonates---a consequence of the evolving fluid chemistry with increasing temperature \citep[e.g.,][]{Romanek2009,Lee2014}. Alongside these second-generation carbonates, hydrated phyllosilicates also begin to appear, which likewise transition from Fe- to Mg-rich compositions with increasing temperature \citep[e.g.,][]{McSween1979,Zolensky1993GeCoA,Rubin2007GeCoA,Takir2013M&PS,Suttle2021GeCoA}. Ceres (with a diameter of $\sim$950\,km) represents the extreme end of the aqueous alteration continuum, where intensive internal heating contributed to differentiation, widespread water mobilization, and transport of thermally processed materials to the outer layers, resulting in abundant Mg-rich phyllosilicates and carbonate species across the surface \citep{Castillo-Rogez2010,deSanctis2016,Carrozzo2018,McSween2018}.

For less massive objects with significantly smaller thermal energy budgets, such as the Trojans ($\lesssim$250\,km), the requisite thermophysical conditions for aqueous alteration might have preferentially occurred in the deep interior, where radioisotope decay was supplemented by accretional heating and gravitational pressure \citep[e.g.,][]{Carry2021,Farkas-Takacs2022}. Meanwhile, in the outermost layers---characterized by loose, porous regolith with low thermal inertia \citep{Emery2006,Dotto2008,Muller2010}---efficient heat dissipation could have forestalled substantial thermal processing, thereby explaining the absence of carbonates on the surfaces of background Trojans observed so far. This scenario could have resulted in a stratified internal composition, with the most aqueously altered material sequestered at depth. 

The observed heterogeneity across the Himalia family (Figure~\ref{fig:comparison}(a)) provides a possible illustrative example of depth-dependent alteration states: the largest fragment Himalia, primarily consisting of the surviving interior of the parent body, features both Mg-rich hydrated phyllosilicates and carbonates, while Lysithea---formed through the reaccretion of material derived from the outer layers of the progenitor---shows only a weak carbonate signature, indicating a less advanced state of thermal processing \citep{Sharkey2025PSJ}. In this context, the Himalia family member Elara presents an intermediate state, with a spectrum containing both carbonates and weak hydrated phyllosilicate signatures that is well represented as a linear combination of Himalia and Lysithea's spectra \citep{Sharkey2025PSJ}. By analogy, the Ennomos family-forming impact may have excavated the progenitor down to the level where internal heating was sufficient to trigger carbonate formation, but not hydrated phyllosilicates. This interpretation is also corroborated by the relatively Mg-poor carbonate composition on Ennomos when compared to Ceres, which indicates less intensive aqueous alteration.

In the second scenario of impact-generated carbonate formation, shock heating triggers melting of subsurface water ice, and the liquid water percolates into the interior, causing thermochemical processing of the refractory constituents across the intrusion front \citep[e.g.,][]{Rubin2012,Vernazza2016,Quirico2018}. Numerical simulations \citep{Jutzi2020Icar} and shock wave experiments \citep{Stewart2005JGRE} have demonstrated that typical Trojan impact velocities of 4--5\,km\,s$^{-1}$ \citep{Marzari1997Icar} yield sufficient pressures to induce water mobilization and aqueous alteration of the regolith. 

In this case, the extent of aqueous alteration is dependent on the specific energetics of the impact, which could explain the dearth of strong carbonate signatures on Eurybates. Specifically, the Ennomos family-forming event may have involved a grazing, but much higher-velocity impact than in the case of the Eurybates family, which did not fully disrupt the progenitor but generated significantly higher temperatures and consequently more advanced aqueous processing across the collisionally resurfaced terrain. The longitudinal variations in the heating extent resulting from such a subcatastrophic impact could have given rise to the observed discrepancies in carbonate band amplitudes between Ennomos's two hemispheres: the deep, broad carbonate band on the $\phi\,=\,0.46$ hemisphere may reflect the thermally processed regolith of the more collisionally altered surface unit, while the carbonate signature on the opposite hemisphere may be primarily due to fine-grained ejecta overlying the original terrain. Across the Trojan population, the possibility of impact-induced carbonates extends beyond collisional families to include large craters, where localized shock heating may produce spatially confined exposures of aqueously altered minerals.

Looking to the future, the NASA Lucy spacecraft will begin its Trojan flyby campaign in 2027 \citep{Levison2021PSJ,Levison2025SSRv,Olkin2021PSJ}. Among the mission targets is Eurybates, and the encounter will offer an unprecedented view of this collisional fragment. Water ice, silicates, carbonates, and ammoniated species are all effectively probed by the onboard instruments, and the exquisite spatial resolution will enable the molecular detections to be examined within the proper geologic context. Combined analyses of the chemical composition, regolith properties, and thermophysical characteristics will yield definitive narratives that elucidate the cumulative effects of formation environment, space weathering, impact alteration, and thermal processing on each target. The insights obtained from the JWST observations of Ennomos presented in this work will undoubtedly play a critical role in guiding the interpretation of the Lucy observations.


\vspace{-0.6cm}
\begin{acknowledgments}
The observations presented in this Letter are associated with JWST Cycle 4 General Observers program \#9078. Funding support was provided by NASA through a grant from the Space Telescope Science Institute, which is operated by the Association of Universities for Research in Astronomy, Inc. under NASA contract NAS 5-03127. The specific observations analyzed can be accessed via \dataset[doi:10.17909/amda-bn89]{https://doi.org/10.17909/amda-bn89}. The measured reflectance spectra of Ennomos, the code used to generate the figures, and all relevant comparison datasets are available on Zenodo.\footnote{\dataset[doi:10.5281/zenodo.25064672]{https://doi.org/10.5281/zenodo.25064672}} The authors thank an anonymous referee for helpful comments that improved the manuscript.
\end{acknowledgments}

\begin{contribution}
I.W. led the conceptualization, observation design, data analysis, interpretation, visualization, and drafting of the manuscript. M.B. contributed to the conceptualization and interpretation, specifically in relation to the selection and curation of published laboratory analog spectra of carbonate samples. J.P.E. carried out the thermal tail removal of the JWST spectra presented in this work and contributed to the data analysis. M.E.B. and K.S.N. contributed to the conceptualization and interpretation. M.B., J.P.E., M.E.B., and K.S.N. reviewed the manuscript.
\end{contribution}

\vspace{-0.25cm}
\facilities{JWST.}
\vspace{-0.15cm}
\software{\texttt{astropy} \citep{astropy2013,astropy2018,astropy2022}, \texttt{jwst} \citep{jwst}, \texttt{jwstspec} \citep{jwstspec}, \texttt{matplotlib} \citep{matplotlib}, \texttt{numpy} \citep{numpy}, \texttt{scipy} \citep{scipy}.}

\vspace{-0.1cm}
\section*{AI Disclosure Statement}
The author(s) declare that they did not use artificial intelligence (AI) tools at any stage of creating this work.


\section*{Appendix A\\JWST Observations}\label{sec:obs}
Ennomos was observed using the NIRSpec integral field unit (IFU) as part of JWST Cycle 4 General Observers program \#9078 (PI: I.~Wong). Two visits targeting near-opposite rotational phases were scheduled: the first occurred on 2026\,February\,10 and lasted from UT\,21:11 to 22:59; the second took place two days later on UT\,2026\,February\,12\,15:21--17:34. For each observation, sets of four dithered exposures were collected with the G235M/F170LP and G395M/F290LP grating/filter combinations, which provide continuous, overlapping wavelength coverage across 1.67--3.16\,$\mu$m and 2.88--5.26\,$\mu$m, respectively, at a spectral resolving power of $\sim$1000. The total exposure times in the two gratings were 467 and 408\,s, respectively. The NRSIRS2RAPID readout mode was selected to minimize the level of detector readnoise \citep{Moseley2010,Rauscher2012}. 

After accounting for instrumental setup overheads, slewing time, filter changes, and detector readouts, the midpoint times of the two JWST observations are UT\,2026\,February\,10\,22:33 and UT\,2026\,February\,12\,17:08, respectively. In this work, the rotational phase $\phi$, which ranges from 0 to 1, is defined assuming the sidereal rotational period of $12.26884\,\pm\,0.00005$\,hr determined from a lightcurve inversion analysis of ground- and space-based photometry \citep{Durech2019}; the zero-point is set to UT\,2021\,July\,14\,07:25 \citep{Emery2023EGU}. Previous ground-based observations demonstrated that the optical to near-infrared (0.7--2.5\,$\mu$m) spectral slope of Ennomos ranges from values approaching those of typical background Trojans near $\phi\,=\,0.0$ to significantly bluer values around $\phi\,=\,0.5$ \citep{Emery2023EGU,Emery2024SSRv}. The scheduling of the JWST observations was designed to sample longitudinal views that correspond to these two spectral slope extrema. The midpoint times of the two JWST observations occurred at $\phi\,=\,0.99$ and $\phi\,=\,0.46$, respectively. 

\section*{Appendix B\\Data Reduction and Spectral Extraction}\label{sec:red}
The data were processed following established best practices for analyzing JWST/NIRSpec IFU observations of small solar system objects \citep[e.g.,][]{Emery2024JWST,Grundy2024,Wong2024PSJ}. The full data reduction and spectral extraction workflow was facilitated by the \texttt{jwstspec} tool \citep{jwstspec}. The uncalibrated stacks of nondestructive detector readouts were downloaded from the Mikulski Archive for Space Telescopes and passed through the first two stages of Version\,2.0.1 of the official JWST calibration pipeline \citep{jwst}. Relevant reference files were drawn from context \texttt{jwst\_1535.pmap} of the JWST Calibration Reference Data System. Most of the parameters for the constituent pipeline steps were kept at their default values, with a few exceptions: (1) the cosmic ray rejection threshold in the \texttt{jump} step of Stage 1 was raised from the default $4\sigma$ to $8\sigma$ in order to prevent spurious rejection of pixels near the core of the target’s point-spread function (PSF); (2) the \texttt{clean\_flicker\_noise} step within Stage 2 was manually activated to address residual readnoise across the detector images. The result of the pipeline processing was fully calibrated IFU data cubes for each dithered exposure, projected to equatorial sky coordinates with a spatial pixel scale of $0\overset{''}{.}1$. The pixel flux values were converted from surface brightness units (MJy\,sr$^{-1}$) to irradiance units (MJy) using the pixel area provided in the file headers.

To prepare each IFU data cube for spectral extraction, all pixels with a nonzero data quality flag were masked. The centroid position of Ennomos's PSF was computed by collapsing the data cube along the wavelength axis to produce the global median frame and fitting a 2D Gaussian. Next, outliers were identified via two different methods. For each wavelength slice in the IFU cube, an iterative 2D $5\sigma$ filter was applied to the region outside of a $7\,\times\,7$\,pixel box centered on the target's centroid. Within the central $7\,\times\,7$\,pixel region, each pixel's spectrum across all wavelength slices was fitted with a cubic spline and passed through an outlier filter that masked all points that deviated from the best-fit spline model by more than $5\sigma$.

The spectra were extracted from the dithered exposures using the empirical PSF fitting method in \texttt{jwstspec}. For each wavelength slice, a template PSF was constructed by subtracting the background from the 20 adjacent wavelength slices and computing the median frame. The inner boundary of the background region was defined as a $21\,\times\,21$\,pixel box centered on Ennomos. The template PSF was then fit to the central wavelength slice with a multiplicative scaling factor and an additive background level offset. The irradiance of Ennomos was measured from the best-fit PSF model using a six-pixel-wide circular aperture. The corresponding uncertainty was obtained by weighting the pixel irradiance uncertainties with the normalized best-fit PSF model and calculating the quadrature sum within the extraction aperture. Outlier points in each individual dither spectrum were trimmed using a 21-point-wide $5\sigma$ moving median filter. The outlier-cleaned dither spectra were combined via a simple mean to produce the final irradiance spectrum. 

The reflectance spectrum was derived by dividing the irradiance of Ennomos by the spectrum of the G-type standard star GSPC\,P330-E, extracted using the same aperture size. The star was observed as part of JWST Cycle 4 calibration program \#7615 and reduced following an identical procedure to the one implemented for Ennomos. Prior to division, the stellar spectrum was Doppler shifted to account for the $-$53\,km\,s$^{-1}$ barycentric radial velocity of the star \citep{Soubiran2018}. This process self-consistently removed any common-mode instrumental systematics while also correcting for wavelength-dependent aperture flux losses.

To assess the sensitivity of the reported absorption features to the specific spectral extraction approach, the reflectance spectra presented in this work were cross-validated against other versions that were produced using different extraction aperture sizes and/or alternative standard star observations obtained during earlier JWST cycles. All of the relevant molecular bands showed statistically indistinguishable band centers and depths across these various versions, thereby demonstrating the robustness of the detected bands.

\section*{Appendix C\\Thermal Tail Removal}\label{sec:tail}
The NIRSpec spectra of Ennomos include a contribution from thermally emitted flux at wavelengths longer than $\sim$4.1\,$\mu$m. Following the methodology described in earlier analyses of JWST asteroid observations \citep{McGraw2024,Wong2024PSJ}, the thermal tail was modeled using the near-Earth asteroid thermal model \citep{Harris1998}, which provides a simple, straightforward framework for computing physically reasonable temperature distributions and the resulting disk-integrated thermal flux. The diameter and geometric albedo of Ennomos were fixed to previously published values \citep{Martin2023}---$D\,=\,98$\,km and $p_v\,=\,0.067$, respectively---and the beaming parameter was varied to match the shape of the thermal tail relative to an assumed continuum profile, which was defined via a linear fit to the spectrum shortward of the left edge of the broad 3\,$\mu$m band. From this analysis, it was determined that the thermal flux is negligible in the region spanning the broad 3\,$\mu$m band and the carbonate features at 3.8--4.0\,$\mu$m and minimal at the 4.25\,$\mu$m CO$_2$ band. Therefore, altering the assumed continuum shape and object properties had no substantive effect on the tail-corrected spectrum or the interpretation of the spectral features.

\section*{Appendix D\\Absorption Band Analysis}\label{sec:abs}

Quantitative analysis of the CO$_2$ and carbonate bands was carried out to determine the band centers and feature amplitudes. First, the local continua were subtracted from the reflectance spectra by fitting a linear function across designated wavelength ranges on both sides of the absorption bands. In the case of the 4.25\,$\mu$m CO$_2$ band, the continuum wavelength ranges were set to 4.10--4.15 and 4.35--4.40\,$\mu$m, while for the carbonate signature, the continuum was based on the reflectance at 3.70--3.75 and 4.10--4.15\,$\mu$m. Next, the continuum-removed spectra were modeled with Gaussian functions: the posterior distributions of the center wavelengths, widths, and amplitudes were computed using a Markov chain Monte Carlo ensemble sampler with 20 walkers and a chain length of 50,000 steps \citep{emcee}. An additional uniform multiplicative scaling factor on the uncertainty array was incorporated as a free parameter to ensure a final reduced $\chi^2$ value of unity and self-consistently generate realistic error bars that reflect the intrinsic scatter in the data. The median and $1\sigma$ uncertainties of each parameter were calculated after trimming an initial burn-in equal to 80\% of the chain length. The 4.10--4.40\,$\mu$m region spanning the CO$_2$ band was modeled as a single Gaussian, while the more complex carbonate signature at 3.70--4.15\,$\mu$m required the inclusion of a second Gaussian profile to adequately match the observed band profile.

\vspace{+0.5cm}
\section*{Appendix E\\Laboratory Carbonate Spectra}\label{sec:lab}

The laboratory spectra of carbonate minerals used for comparison with Ennomos's carbonate features were drawn from the compilation presented in \citet{Bishop2021E&SS}, which was based on reflectance spectroscopy of a diverse collection of anhydrous carbonate samples. The data files containing the measured continuum-removed reflectance spectra are available at the SETI Institute Data Repository.\footnote{\url{https://dmp.seti.org/jbishop/carbonates_xxi/}} The laboratory dataset spans a broad range of crystal structures and relative cation abundances, and the handful of spectra plotted in Figure~\ref{fig:comparison}(b) is a representative subset. Several of the carbonate samples were sieved to multiple grain size separates; in general, the locations of maximum absorption do not show a strong correlation with grain size, and when possible, the smallest grain size range was chosen for spectral comparison. The mineral name, sample identification code, chemical formula, and grain size range for each of the selected laboratory carbonate spectra are provided in Table~\hyperref[tab:carbonates]{E1}. The laboratory carbonate spectra were scaled to match the measured band amplitude in the $\phi\,=\,0.46$ Ennomos spectrum ($\sim$4\%).

{
    \makeatletter
    \renewcommand{\fnum@table}{Table E1} 
    \makeatother
    \begin{deluxetable}{lccc}[t!]
    \tablewidth{0pc}
    \setlength{\tabcolsep}{1.5pt}
    \tabletypesize{\small}
    \renewcommand{\arraystretch}{0.9}
    \tablecaption{Laboratory Carbonate Spectra Used for Comparison with Ennomos}
    \label{tab:carbonates}
   
    \tablehead{Mineral & Sample ID & Chemical Formula  &  Grain Size Range 
    }
    \startdata
    Calcite & JB1458 & CaCO$_3$ & $<$45\,$\mu$m \\
    Mg-calcite & JB826 & Ca$_{0.82}$Mg$_{0.18}$CO$_3$ & $<$125\,$\mu$m \\
    Mg-siderite & JB1462 & Ca$_{0.03}$Mg$_{0.31}$Fe$_{0.66}$CO$_3$ & $<$45\,$\mu$m \\
    Dolomite & HS102B &  Ca$_{0.59}$Mg$_{0.41}$CO$_3$ & $<$75\,$\mu$m \\
    Fe-dolomite & JB830 & Ca$_{0.43}$Fe$_{0.57}$CO$_3$ & $<$125\,$\mu$m \\
    Magnesite & JB1161 & Mg$_{0.995}$Fe$_{0.005}$CO$_3$ & $<$45\,$\mu$m \\
    Natrite & JB1744 & Na$_2$CO$_3$ & $<$125\,$\mu$m \\
    \enddata
     
    \vspace{-1cm}
    \end{deluxetable}
}

\vspace{-0.15cm}
{\small\bibliography{references}{}}
\bibliographystyle{aasjournalv7.1}

\end{document}